\documentclass[aps,physrev,reprint,amsmath,amssymb,floatfix,superscriptaddress]{revtex4-2}
\usepackage{graphicx}
\usepackage{xcolor}
\usepackage{float}
\usepackage{bm}
\usepackage[colorlinks=true,linkcolor=blue,citecolor=blue,urlcolor=blue]{hyperref}
\newcommand{\figfile}[2]{\IfFileExists{#2}{\includegraphics[width=#1]{#2}}{\fbox{\parbox{#1}{\centering\vspace{2cm}Missing figure file: \texttt{\detokenize{#2}}\vspace{2cm}}}}}

\begin{document}

\title{Phase-space analysis and observational constraints for a power-law model of $f(R)$ gravity}

\author{Sayantan Dey}
\email{sayantand84@gmail.com}
\affiliation{Center for Quantum Engineering, Research, and Education, TCG CREST, Kolkata - 700091, India}

\begin{abstract}
In recent years, interest has grown in modified gravity theories as a way to better understand the late-time acceleration of the universe. This work studies the power-law model $f(R) = R - \alpha R_C (R/R_C)^n$, with $0 < n < 1$.
A dynamical system analysis finds two further fixed points that are linearly stable for parts of this range. Both lie at $R < 0$, where the model is not defined. Among the isolated fixed points, the de Sitter point is therefore the only physical attractor, and a saddle matter era precedes it.
We then constrain the background expansion with cosmic chronometers, DESI DR2 baryon acoustic oscillations, and Pantheon+ supernovae. We sample the posterior with an ensemble sampler and cross-check the result with nested sampling.
With a flat prior, we find $n < 0.20$ at $95\%$ confidence, and the posterior peaks at $n \simeq 0.11$. This limit does not depend on the bounds of the flat prior. With a logarithmic prior it tightens to $n < 0.17$.
For every prior we considered, the Bayesian evidence ratio relative to $\Lambda$CDM is inconclusive. The data therefore do not significantly prefer this model.
\end{abstract}

\maketitle
\section{Introduction}
\label{sec:1}
Cosmological observations over the last few decades
have revealed that the present universe is undergoing an accelerated expansion and a transition from a decelerating phase to the current accelerated phase occurred during the late time phase
of cosmic evolution. Observation of luminosity distance and redshift measurements of Type Ia supernovae (SNe Ia) events \cite{r1,r2,r3,r4}
provided the initial evidences in favour of these observations.
These observations receive additional confirmation through the detection of baryon acoustic oscillations  \cite{r5,r6}, the study of cosmic microwave background radiation\cite{r7,r8,r9,planck18}, and the analysis of the power spectrum of matter distributions throughout the universe \cite{r10,r11}.  The commonly employed term to characterize the root cause behind the observed cosmic acceleration during late-time is `dark energy' which is postulated as a hypothetical form of unclustered energy  that exerts a negative pressure,  opposing thereby the gravitational attraction, ultimately leading to the cosmic acceleration.

Einstein's field equations, which are a cornerstone of the general theory of relativity, describe how the presence of matter and energy in the cosmos shapes the geometry of spacetime. These equations have proven to be exceptionally effective in elucidating gravitational interactions across a wide spectrum of scenarios, encompassing everyday experiences, as well as celestial observations and experimental contexts.

When Einstein's equations are employed to describe the universe at large scales with a homogeneous and isotropic
spacetime geometry described by the Friedmann-Robertson-Walker (FRW) metric,  they yield the Friedmann equations of form:
\begin{align}
\left(\frac{\dot{a}}{a}\right)^2
&= \frac{8\pi G}{3}\rho - \frac{K}{a^2}
\label{eq:a1}\\
\left(\frac{\ddot{a}}{a}\right)
&= - \frac{4\pi G}{3} (\rho + 3p)
\label{eq:a2}\,,
\end{align}
where the curvature constant $K$ and time-dependent scale factor $a(t)$ that accommodates
the observed expansion of the universe characterize the FRW metric and
the content of the universe being  considered to be
an ideal fluid with energy density  $\rho$ and  pressure  $p$. $G$ is the Newton's gravitational constant.
With the matter and radiation components of the universe, the expression $(\rho+3p)$ in Eq.\ (\ref{eq:a2}) is
always   positive, leading to the conclusion that $\ddot{a}$ is invariably negative throughout the entire cosmic timeline. Consequently, according to the Einstein equation, this results in a decelerating expansion of the universe, thereby failing to generate the desired late-time acceleration.

Numerous theoretical approaches, emerging from diverse perspectives, have been developed to construct models aimed at elucidating the phase of accelerated cosmic expansion. One notable model in this regard is the $\Lambda$-CDM model \cite{r12,planck18}, which closely aligns with contemporary cosmological observations but grapples with the fine-tuning problem when scrutinized through the lens of particle physics.
Furthermore, alternative field-theoretic models have been put forth, involving the introduction of (scalar) fields as constituents of the universe, resulting in the generation of specific forms of the energy-momentum tensor featuring negative pressure within Einstein's equations. These models include quintessence \cite{r13} and k-essence \cite{r14}, wherein the driving mechanisms behind cosmic acceleration are scalar fields characterized by slowly evolving potentials and scalar field kinetic energy, respectively.

Another vital class of models, referred to as modified gravity models, seek to explain the cosmic acceleration by manipulating the geometry itself, without making alterations to the energy-momentum tensor within Einstein's equations. These modifications predominantly relate to the geometric aspect of Einstein's equation, often originating from higher-order corrections within the Einstein-Hilbert action.
The simplest form of modification entails substituting the Ricci scalar $R$ in the Einstein-Hilbert action with an arbitrary function of $R$ denoted as $f(R)$ \cite{sf10,no11,r16,noo17}. The meticulous selection and justification of this specific arbitrary function play a pivotal role in all modified gravity models. Theoretical considerations, including the requirement for a theory that avoids various instabilities while maintaining stable perturbations, as well as its ability to accurately replicate observed cosmic evolutionary patterns and the behaviour of local systems, serve as the primary means for  constraining these $f(R)$ models.

Obtaining analytical solutions for $f(R)$ theories in the context of modified gravity is an exceedingly difficult task due to the presence of nonlinear terms in the field equations. To address this challenge, one can employ dynamical system analysis \cite{r15,bah18}
as an alternative approach. This method assesses the stability of cosmological solutions, and thus whether physically plausible cosmic histories arise, and it can also restrict the parameter space of a model before it is compared with data. The dynamical system analysis of $f(R)$ gravity was further developed in \cite{oo19,oo18,oo17}.

There exist two different approaches  for describing the gravitational field's behavior and its interaction with matter. The more commonly utilized approach, known as the metric formalism, takes the connection to be the Levi-Civita connection of the metric $g_{\mu\nu}$, so that the metric is the only independent gravitational variable. In contrast, the Palatini formalism treats the metric and the connection as independent variables and varies them separately to derive equations of motion. For a general $f(R)$ the two approaches give different field equations \cite{sf10}.

For the purposes of this study, we exclusively consider the metric formalism. Within this formalism, a selection of $f(R)$ models has been examined in the context of cosmological viability (see \cite{r16} and \cite{r17}). Notable ones include the Hu \& Sawicki model  \cite{r18}, the Starobinsky model \cite{r19}, the Tsujikawa model \cite{r20}, the exponential model \cite{r21}, and arcTanh models \cite{r22}, among others. More realistic $f(R)$ models were proposed in \cite{no06,no08}. In our investigation, we focus on a specific model defined by the equation:
\begin{align}
f(R) &= R - \alpha R_C (R/R_C)^n
\label{eq:a3}
\end{align}
with $0 < n < 1$ and $\alpha, R_C >0$.
The cosmological dynamics of this form have been studied previously
\cite{li07,apt07,r15,r17},
and the model reduces to $\Lambda$CDM as $n\to0$. Here we revisit its phase
space, paying particular attention to the domain $R\geq0$, and constrain
its background expansion with recent data.

Our main results are the following. (i) Apart from the de Sitter point,
two other fixed points are linearly stable in parts of the parameter
range, but these stable branches lie at $R<0$, where the model is not
defined. The de Sitter point is therefore the only physical attractor
among the isolated fixed points. (ii) From cosmic chronometers, DESI DR2
BAO and Pantheon+ supernovae, we find $n<0.20$ (95\%) for a flat prior.
We show how this limit depends on the prior on $n$, and we find an
inconclusive Bayesian evidence ratio with respect to $\Lambda$CDM.

Local gravity tests require $n\lesssim10^{-10}$
\cite{ct08,r16}, which is far
stronger than the bound obtained here. Our limit therefore does not relax
or improve the local constraint, and it does not imply that values of $n$
near $0.1$ are viable. It only quantifies the deviation from $\Lambda$CDM
allowed by the background data considered, under our assumptions of
spatial flatness and the stated priors.
Our main results are the following. (i) Two fixed points that are linearly stable in parts of the parameter range lie at $R<0$, where the model is undefined, so the de Sitter point is the only physical attractor. (ii) From cosmic chronometers, DESI DR2 BAO and Pantheon+ supernovae we find $n<0.20$ (95\%) for a flat prior, we show how this limit depends on the prior on $n$, and we find an inconclusive Bayesian evidence ratio with respect to $\Lambda$CDM.

In Sec.\ \ref{sec:2} we present a brief outline of
the theoretical framework of
$f(R)$-gravity and in Sec.\ \ref{sec:3}, we provide
the basics of the dynamical technique and the results
of the dynamical analysis for the model in Eq.\ (\ref{eq:a3}).
The observational constraints are obtained in Sec.\ \ref{sec:obs}.
We present the conclusions in Sec.\ \ref{sec:4}. The numerical implementation, the convergence diagnostics, the prior-dependence study and the derivation of the eigenvalues at the de Sitter point are given in the Appendix (subsections \ref{app:num}--\ref{app:p2}).

\section{A Brief outline of the framework of $f(R)$-Gravity}
\label{sec:2}
The generalized Einstein-Hilbert action in the context of $f(R)$ theories can be expressed as follows:
\begin{align}
S &= \dfrac{1}{2\kappa^{2}}\int d^{4}x\sqrt{-g} f(R) + S_{m}\,.
\label{eq:a4}
\end{align}
Here $\kappa^{2} = 8\pi G$, $g$ represents the determinant of the metric tensor, $S_m$ stands for the action corresponding to the matter (and radiation) field. Variation
of the above action with respect to the metric tensor gives
the field equation in metric formalism as
\begin{multline}
F(R)R_{\mu\nu}-\frac{1}{2}f(R)g_{\mu\nu}\\
-\nabla_{\mu}\nabla_{\nu} F(R)+g_{\mu\nu}\Box  F(R) = \kappa^{2} T_{\mu\nu}
\label{eq:a5}
\end{multline}
where $ F(R)= df/dR \equiv f_{,R}$ , $\Box = \nabla_{\mu}\nabla^{\mu}$ and $T_{\mu\nu}$ is given by
\begin{align}
T_{\mu\nu} &= \dfrac{-2}{\sqrt{-g}} \dfrac{\delta S_{m}}{\delta g^{\mu\nu}}
\label{eq:a6}
\end{align}
Taking trace on both sides of Eq.\ (\ref{eq:a5}) we get
\begin{align}&3\Box F(R)+F(R)R-2f(R)=\kappa^{2}T
\label{eq:a7}
\end{align}
where $T=g^{\mu\nu}T_{\mu\nu}$. It's worth noting that in this context, the relationship between the Ricci scalar $R$, and the trace $T$, is differential rather than algebraic, as seen in General Relativity, where we have the equation $R+\kappa^{2}T=0$. This distinction suggests that the field equations of $f(R)$ theories will allow for a broader range of solutions compared to Einstein's theory. 

As discussed in \cite{r16,r17,dk03}, the conditions that have to
be satisfied by any viable $f(R)$ model are listed below along
with the corresponding considerations from which they arise.
\begin{itemize}
\item $f_{,R}>0$ for $R>R_0$ (to avoid anti-gravity);
\item $f_{,RR}>0$ for $R>R_0$ (consistency with local gravity tests);
\item $f(R)\approx R-2\Lambda$ for $R\gg R_0$ (consistency with local gravity tests and existence of a matter-dominated epoch);
\item $0<Rf_{,RR}/f_{,R}<1$ at $r=-Rf_{,R}/f=-2$ (stability of the late-time de Sitter solution)
\end{itemize}
where, $R_0$ in the above expressions is the
value of the Ricci scalar at present epoch.
For the model in Eq.\ (\ref{eq:a3}) with $0<n<1$ and $\alpha, R_C>0$, one has $f_{,RR}>0$ for $R>0$, while $f_{,R}>0$ for $R>R_0$ requires $\alpha n (R_0/R_C)^{n-1}<1$. The de Sitter point has $m=n/2$ and is therefore stable. The third condition is satisfied only approximately, for small $n$.

We considered the universe to be isotropic and
homogeneous at large scale and described by spatially flat
FRW metric (i.e. with $K=0$):
\begin{align}
ds^2 &= -dt^2 + a^2(t) \Big{[} dr^2 + r^2(d\theta^2 + \sin^2\theta d\phi^2)\Big{]}
\label{eq:a8}
\end{align}
where $t$ is the cosmic time, $a(t)$ is the scale factor
and $(r,\theta,\phi)$ represent the comoving coordinates.
For this flat FRW spacetime geometry the Ricci scalar $R$
is related to the Hubble parameter $H \equiv \dot{a}/a$ by
the relation
\begin{align}
R &= 6(2H^2 + \dot{H})
\label{eq:a9}
\end{align}
In the framework of the FLRW universe, which is filled with an ideal perfect fluid characterized by energy density $\rho$ and pressure $p$, the modified field equations (\ref{eq:a5}) can be expressed as follows for the `00' and `$ii$' components:
\begin{align}
3FH^{2} &= \kappa^{2}\rho + \dfrac{1}{2}(FR-f)-3H\dot{F}
\label{eq:a10}\\
 -2F\dot{H} &= \kappa^{2}(\rho + p)+\ddot{F}-H\dot{F}
\label{eq:a11}
\end{align}
We can further decompose the energy density $\rho$ as the sum of two components: $\rho = \rho_m + \rho_r$, where $\rho_m$ represents the energy density due to matter, and $\rho_r$ represents the energy density due to radiation. Additionally, assuming that the matter component is nonrelativistic (similar to dust), the pressure $p_m$ due to matter is negligible ($p_m \sim 0$). Therefore, the total pressure of the fluid is solely due to radiation and is equal to one-third of the radiation energy density, expressed as $p = \rho_r/3$. Under such considerations, Eqs.\ (\ref{eq:a10})
and (\ref{eq:a11}) take the following forms:
\begin{align}
 3FH^{2} &= \kappa^{2}(\rho_m + \rho_r) + \dfrac{1}{2}(FR-f)-3H\dot{F}
\label{eq:a12}\\
 -2F\dot{H} &= \kappa^{2}( 4 \rho_r /3 + \rho_m  )+\ddot{F}-H\dot{F}
\label{eq:a13}
\end{align}
Note that,
we can alternatively represent Eq. (\ref{eq:a12}) using density parameters associated with matter, radiation, and geometric curvature (GC) within the framework of the modified gravity theory as
\begin{align}
\Omega_m + \Omega_r + \Omega_{\rm GC} &= 1
\label{eq:a13a}
\end{align}
where
\begin{align}
\Omega_{m} &\equiv \dfrac{\kappa^{2}\rho_{m}}{3FH^{2}}\,,\notag\\
\Omega_{r} &\equiv \dfrac{\kappa^{2}\rho_{r}}{3FH^{2}} \,,\notag\\
\Omega_{\rm GC} &\equiv \dfrac{1}{3FH^{2}}
\left[\dfrac{1}{2}(FR-f)-3H\dot{F}\right]
\label{eq:13b}
\end{align}
Note that the density parameters are normalised by $3FH^2$ rather than $3H^2$, so that $\Omega_{m0}$ below is not the same quantity as the usual matter density parameter of $\Lambda$CDM, although the two coincide as $n\to0$.

\section{Results of Dynamical analysis}
\label{sec:3}
Following the approach as in \cite{r17}, we define the dimensionless variables
\begin{align}
x_{1}&\equiv -\dfrac{\dot {F}}{HF}\,,\notag\\
x_{2}&\equiv -\dfrac{f}{6FH^{2}}\,,\notag\\
x_{3}&\equiv \dfrac{R}{6H^{2}}=\dfrac{\dot{H}}{H^{2}}+2\,,\notag\\
x_{4}&\equiv \dfrac{\kappa^{2}\rho_{r}}{3FH^{2}}
\label{eq:a14}
\end{align}
Expressing the density parameters associated with various components in terms of the dimensionless quantities $x_i$, we can write
\begin{align}
\Omega_{m}  &= 1 -x_{1}-x_{2}-x_{3}-x_{4}\,,\notag\\
\Omega_{r}  &= x_{4}\,,\notag\\
\Omega_{\rm GC} &= x_1 + x_2 + x_3
\label{eq:a15}
\end{align}
By introducing a dimensionless parameter, $N = \ln a$, to account for temporal variations,
we can represent the
Eqs.\ (\ref{eq:a12}) and (\ref{eq:a13}) as the following
set of autonomous equations:
\begin{align}
y_1 \equiv \dfrac{dx_{1}}{dN} &= -1-x_{3}-3x_{2}+x_{1}^{2}-x_{1}x_{3}+x_{4} \label{eq:a16}\\
y_2 \equiv \dfrac{dx_{2}}{dN} &= \dfrac{x_{1}x_{3}}{m}-x_{2}(2x_{3}-4-x_{1}) \label{eq:a17}\\
y_3 \equiv \dfrac{dx_{3}}{dN}&=-\dfrac{x_{1}x_{3}}{m}-2x_{3}(x_{3}-2)\label{eq:a18}\\
y_4 \equiv \dfrac{dx_{4}}{dN}&=-2x_{3}x_{4}+x_{1}x_{4} \label{eq:a19}
\end{align}
where
\begin{align}&m\equiv\dfrac{d \ln F}{d\ln R} = \dfrac{Rf_{,RR}}{f_{,R}}
\quad \mbox{and }
r\equiv-\dfrac{d \ln f}{d\ln R}=-\dfrac{Rf_{,R}}{f}=\dfrac{x_{3}}{x_{2}}
\label{eq:a20}
\end{align}
The effective equation of state $\omega_{\rm eff}$
can then be expressed as
\begin{align}
\omega_{\rm eff}
&\equiv
 -1 - \frac{2}{3}\dfrac{\dot{H}}{H^2}
= - \frac{1}{3}(2x_3 - 1)
\label{eq:a21}
\end{align}
Given that both $m$ and $r$ are functions of $R$, it is possible, in principle, to consider $m$ as a function of $r$, denoted as $m = m(r)$.

The fixed points of the system correspond to
the solutions $y_i \equiv dx_i/dN = 0$.
Through a linear stability analysis, we can determine the nature of these fixed points by examining the eigenvalues of the Jacobian matrix
$J = \Big{\vert}\Big{\vert}\dfrac{\partial y_i}{\partial x_j}\Big{\vert}\Big{\vert}$ evaluated at the fixed points.
The fixed points can be categorized as either hyperbolic or non-hyperbolic. If all the eigenvalues of the Jacobian matrix $J$ have a non-zero real part at any fixed point, it is classified as a hyperbolic fixed point. Otherwise, it is termed a non-hyperbolic fixed point.
For non-hyperbolic fixed points, linear stability theory is insufficient, and alternative methods such as Lyapunov's method or Central manifold theory must be employed to determine their nature \cite{bah18}.
However, in the case of a hyperbolic fixed point, the nature of the fixed point can be inferred based on the signs of the real parts of its eigenvalues. If all the eigenvalues possess a positive real part, the corresponding fixed point is unstable and acts as a repeller. On the other hand, if all the eigenvalues have a negative real part, it is considered a stable fixed point or attractor. When at least a pair of eigenvalues have real parts with opposite signs, the fixed point is classified as a saddle point.

We now employ the previously outlined analytical approach to examine the $f(R)$ model specified in Eq.\ (\ref{eq:a3}).
Our primary focus is on the late-stage cosmic evolution, during which the energy density attributed to the radiation component becomes negligible. Consequently, we set $x_4=0$ in the autonomous equations (\ref{eq:a16}), (\ref{eq:a17}), and (\ref{eq:a18}), while excluding Equation (\ref{eq:a19}). This results in a set of three autonomous equations for the system, as follows:
\begin{align}
 \dfrac{dx_{1}}{dN} &= -1-x_{3}-3x_{2}+x_{1}^{2}-x_{1}x_{3}  \label{eq:a22}\\
 \dfrac{dx_{2}}{dN} &= \dfrac{x_{1}x_{3}}{m}-x_{2}(2x_{3}-4-x_{1}) \label{eq:a23}\\
 \dfrac{dx_{3}}{dN}&=-\dfrac{x_{1}x_{3}}{m}-2x_{3}(x_{3}-2)\label{eq:a24}
\end{align}
Additionally, for the considered $f(R)$ model, we have the following relationships:
\begin{align}&r = \dfrac{x_{3}}{x_{2}} \quad \mbox{and } \quad m(r) = n\left(\dfrac{r+1}{r}\right) = n\left(\dfrac{x_{2}+x_{3}}{x_{3}}\right)
\label{eq:a25}
\end{align}
The autonomous system described by Eqs.\ (\ref{eq:a22},\ref{eq:a23},\ref{eq:a24})
has four isolated fixed points $P_1$--$P_4$ at which $m(r)$ is regular or non-zero, together with a matter point $P_M$ which is reached as the limit $m\to+0$, $r\to-1$. These are listed in Table \ref{tab:1} with the corresponding values of $\omega_{\rm eff}$ and $\Omega_m$.
\begin{table*}
\centering
\begin{tabular}{ccccc}
&& $(x_1,x_2,x_3)$ & $\omega_{\rm eff} $ & $\Omega_m $\\
\hline
$P_1$ &:& $(-4,5,0)$  & $1/3$ & $0$ \\
$P_2$ &:& $(0,-1,2)$  & $-1$ & $0$ \\
$P_3$ &:& $\left(\dfrac{3n-3}{n}, \dfrac{3-4n}{2n^{2}}, \dfrac{4n-3}{2n}\right)$ & $\dfrac{1-n}{n}$ & $ \dfrac{-3+13n-8n^{2}}{2n^{2}}$\\
$P_4$ &:& $\left(\dfrac{2 (2-n)}{2 n-1},\dfrac{5-4 n}{2 n^2-3 n+1},\dfrac{n (4 n-5)}{2 n^2-3 n+1}\right)$ & $-\dfrac{1}{3}\left(\dfrac{6n^{2}-7n-1}{2n^{2}-3n+1}\right)$ & $0$\\
$P_M$ &:& $\left(0,-\dfrac{1}{2},\dfrac{1}{2}\right)$ & $0$ & $1$\\
\hline
\end{tabular}
\caption{Fixed points of the autonomous system described by Eqs.\ (\ref{eq:a22},\ref{eq:a23},\ref{eq:a24}) and the values of $\omega_{\rm eff} $ and  $\Omega_m $ at the fixed points.}
\label{tab:1}
\end{table*}

There are also limit points $(\pm1,0,0)$, at which $m$ depends on the direction of approach. They have $R=0$ and $\omega_{\rm eff}=1/3$, and do not describe the matter or accelerating eras of interest here.

\subsection{Physical domain}
\label{sec:domain}
For $R<0$ the term $(R/R_C)^n$ is not real for general $n$ in $(0,1)$. Physical solutions therefore require $R=6H^2x_3\ge0$, that is $x_3\ge0$. This condition matters here because linear stability of a point of the autonomous system does not guarantee that the point belongs to the model: the form of $m(r)$ in Eq.\ (\ref{eq:a25}) is algebraically well defined for either sign of $R$. At $P_3$ one has $x_3<0$ for $n<3/4$, and at $P_4$ one has $x_3<0$ for $n<1/2$. The point $P_1$ lies on the boundary $R=0$.

\subsection{Nature of the fixed points}

For the purpose of conducting a stability analysis, we calculate the eigenvalues of the Jacobian matrix $J$. This matrix is of dimension $3\times 3$ since we have excluded the radiation component. Below, we elaborate on the pertinent findings of this analysis.

\textit{$P_1$.} The eigenvalues of $J$ at the fixed point $P_1$ are $-5,4,-3$, each of which is independent
of the model parameters. Since a pair of eigenvalues have
opposite sign, $P_1$ is a saddle point.

At this point $R=0$ and $\omega_{\rm eff}=1/3$, so the expansion is decelerating, as in a radiation-dominated universe, although $\Omega_r=0$ and $\Omega_{\rm GC}=1$. It cannot account for the present acceleration.

\textit{$P_2$.} The eigenvalues corresponding to the point $P_2$ are
\begin{align*}
\lambda_1 &= -3\,,\\
\lambda_{2,3} &= -\dfrac{3}{2} \mp\dfrac{i}{2\sqrt{n}}\sqrt{32 - 25n}\,.
\end{align*}
(The derivation is given in Appendix \ref{app:p2}.) Since $(32 - 25n)>0$ for $0<n<1$, the eigenvalues $\lambda_2$ and $\lambda_3$ form a complex conjugate pair with real part $-3/2$. All three eigenvalues possess a negative real part, so $P_2$ is a stable spiral attractor. At this point $\omega_{\rm eff} = -1$ and $\Omega_{\rm GC} = 1$ ($\Omega_m = 0$). Consequently, $P_2$ corresponds to a phase of cosmic acceleration driven by the geometric curvature term arising from the $f(R)$ modification.

The imaginary parts imply that nearby trajectories approach $P_2$ through damped oscillations in $N$, with amplitude decreasing as $e^{-3N/2}$. The oscillation frequency, $\tfrac12\sqrt{(32-25n)/n}$, grows without bound as $n\to0$, as expected for a limit in which the model approaches $\Lambda$CDM and $m\to0$. Since $m(P_2)=n/2$ lies between $0$ and $1$, the stability condition of the de Sitter point is satisfied over the whole parameter range. On this solution $H$ is constant and $R=12H^2>0$.

\textit{$P_3$.} The eigenvalues of $J$ corresponding to the point $P_3$ are obtained as
\begin{align*}
\lambda_1 &= \dfrac{3 \left(n^3-2 n^2+n\right)}{(n-1) n^2}\,,\\
\lambda_{2,3} &= \dfrac{-3 n^2 + 3 n \mp n\sqrt{Q}}{4 (n-1) n^2}\,
\end{align*}
where $Q=256 n^4-864 n^3+1025 n^2-498 n+81$.
All eigenvalues have negative real parts for $n_\ast<n<3/4$, where $n_\ast=(13-\sqrt{73})/16\simeq0.279$. However, $x_3=(4n-3)/(2n)<0$ in this range, so that $R<0$, where $(R/R_C)^n$ is not real for general $n$. Hence this stable branch lies outside the domain of the model. For $n>3/4$, where $R>0$, $P_3$ is not stable. Moreover, $\omega_{\rm eff}=(1-n)/n\ge0$, so $P_3$ does not describe acceleration.

\textit{$P_4$.} The eigenvalues of $J$ corresponding to the point $P_4$ are
\begin{align*}
\lambda_1 &=  -\frac{2 (n-2)}{2 n-1} \,,\\
\lambda_2 &= \frac{-8 n^2+13 n-3}{2 n^2-3 n+1} \,,\\
\lambda_3 &=  \frac{5-4 n}{n-1}
\end{align*}
All three are negative for $0<n<n_\ast$, where $P_4$ exchanges stability with $P_3$. In this range $x_3<0$, so again $R<0$ and the point is not physical. For $1/2<n<1$ one has $R>0$ and $\omega_{\rm eff}<-1$ (a phantom-like solution), but $P_4$ is then a saddle.

\textit{$P_M$.} For the matter point $P_M$ the linearised system is singular, and it must be approached as a limit \cite{r15}. With $m'(r=-1)=-n$, the eigenvalues as $m\to+0$ are $3(1-n)$ and $-3/4\pm i\infty$. The real parts have opposite signs, so $P_M$ is a saddle for $0<n<1$: the universe can spend a period close to matter domination and then leave it.
 The imaginary parts, which grow without bound as $m\to0$, correspond to rapid oscillations about the matter solution. The condition $m'(r=-1)=-n>-1$ is the one required for a trajectory to be able to leave the matter point towards the accelerating region \cite{r15}. The approach $m\to+0$ also keeps $f_{,RR}>0$. We have checked numerically that, in the matter era, the departure from the matter solution grows as $e^{3(1-n)N}$, in agreement with the saddle eigenvalue $3(1-n)$ (measured growth rates $2.85$, $2.40$ and $1.50$ for $n=0.05$, $0.2$ and $0.5$, against $3(1-n)=2.85$, $2.40$ and $1.50$).

\begin{figure}
\centering
\figfile{\columnwidth}{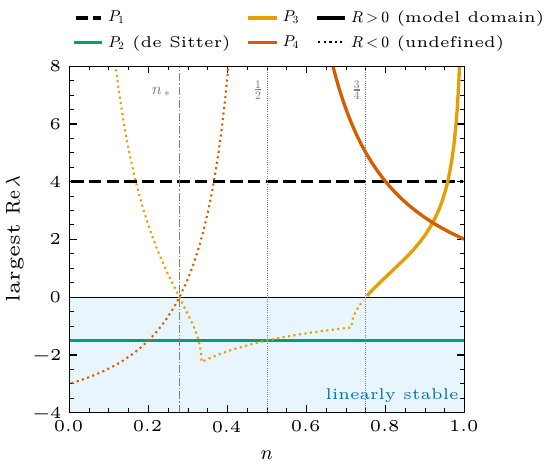}
\caption{Largest real part of the Jacobian eigenvalues at $P_1$--$P_4$ as a function of $n$. A point is linearly stable where the curve lies in the shaded region (below zero). Solid segments have $R>0$, where the model is defined; dotted segments have $R<0$, where $(R/R_C)^n$ is not real. $P_4$ is stable for $n<n_\ast\simeq0.279$ and $P_3$ for $n_\ast<n<3/4$, but both stable branches lie entirely at $R<0$. The de Sitter point $P_2$ is a stable spiral for all $0<n<1$ (largest real part $-3/2$). $P_4$ and $P_3$ are singular at $n=1/2$ and $n=3/4$, respectively.}
\label{fig:stab}
\end{figure}

\begin{figure}
\centering
\figfile{\columnwidth}{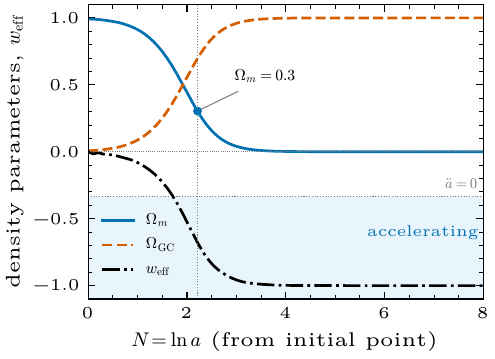}
\caption{Evolution of $\Omega_m$, $\Omega_{\rm GC}$ and $\omega_{\rm eff}$ for $n=0.1$, neglecting radiation, starting in the matter era with $\alpha(R/R_C)^{n-1}=0.01$. $N=\ln a$ is measured from the initial point. The shaded region is accelerated expansion ($\omega_{\rm eff}<-1/3$) and the dot marks $\Omega_m=0.3$.}
\label{fig:evo}
\end{figure}

The largest real parts of the eigenvalues at $P_1$--$P_4$ are shown in Fig.\ \ref{fig:stab}. A numerical solution starting in the matter era is shown in Fig.\ \ref{fig:evo}. It evolves from $\Omega_m\simeq1$, $\omega_{\rm eff}\simeq0$ to the de Sitter attractor.

\subsection{Summary of stability and cosmological history}
The results are collected in Table \ref{tab:stab}.

\begin{table}
\centering
\begin{tabular}{llll}
\hline
Point & Linearly stable & $R\ge0$ & Interpretation\\
\hline
$P_1$ & never (saddle) & $R=0$ & decelerating\\
$P_2$ & $0<n<1$ & all $n$ & de Sitter attractor\\
$P_3$ & $n_\ast<n<3/4$ & $n\ge3/4$ & no physical attractor\\
$P_4$ & $0<n<n_\ast$ & $n>1/2$ & saddle where $R>0$\\
$P_M$ & never (saddle) & all $n$ & matter era\\
\hline
\end{tabular}
\caption{Stability and physical domain of the fixed points, with $n_\ast=(13-\sqrt{73})/16$.}
\label{tab:stab}
\end{table}

The stable ranges of $P_3$ and $P_4$ never overlap their ranges with $R>0$. The relevant cosmological sequence is therefore a passage near $P_M$ followed by an approach to $P_2$. This conclusion rests on a local, linear analysis of the finite fixed points. It does not cover points at infinity or a global study of the phase space, and the numerical solution shows the transition for a particular initial condition rather than for all of them.

\section{Observational constraints}
\label{sec:obs}
\subsection{Expansion history}
We integrate Eqs.\ (\ref{eq:a22})--(\ref{eq:a24}) from deep in the matter era, with $y_i^{\rm in}\equiv\alpha(R/R_C)^{n-1}=10^{-3}$ and
\begin{align*}
x_1&=3m\,,\qquad x_3=\frac12\,,\\
x_2&=-\frac{1-y_i^{\rm in}}{2(1-ny_i^{\rm in})}\,,\\
m&=\frac{n(1-n)y_i^{\rm in}}{1-ny_i^{\rm in}}\,.
\end{align*}
The present epoch $N_0$ is defined by $\Omega_m(N_0)=\Omega_{m0}$, with $\Omega_m$ as in Eq.\ (\ref{eq:13b}). The redshift is $z=e^{N_0-N}-1$ and
\begin{equation*}
H(z)=H_0\exp\left[\int_{N_0}^{N}(x_3-2)\,dN'\right].
\end{equation*}
Radiation is neglected, as all the data used are at $z<2.4$. The results are insensitive to the value of $y_i^{\rm in}$: changing it between $10^{-4}$ and $10^{-2}$ changes the minimum $\chi^2$ by at most $0.06$ (Appendix \ref{app:num}).

\subsection{Data and method}
We use the following data.
\begin{itemize}
\item 32 cosmic chronometer (CC) measurements of $H(z)$ \cite{jl02,cc1,jim03,sim05,ste10,cc2,zha14,cc3,cc4,rat17,bor22}. For the 15 points of \cite{cc2,cc3,cc4} we include the covariance from the initial mass function and stellar population synthesis systematics \cite{cccov,cc1}.
\item 13 baryon acoustic oscillation (BAO) distance measurements from DESI DR2 with their covariance \cite{desi}. The model quantities are $D_M=c\int_0^z dz'/H$, $D_H=c/H$ and $D_V=(zD_M^2D_H)^{1/3}$, each divided by the sound horizon $r_d$.
\item 1590 Pantheon+ SNe Ia with $z>0.01$ and the full statistical and systematic covariance $C$ \cite{pp1,pp2}. With residuals $\Delta_i=m_{B,i}-5\log_{10}[(1+z_{{\rm hel},i})D_M(z_{{\rm HD},i})]$, the unknown absolute magnitude is marginalised analytically, $\chi^2_{\rm SN}=\Delta^TC^{-1}\Delta-({\bf 1}^TC^{-1}\Delta)^2/({\bf 1}^TC^{-1}{\bf 1})$.
\end{itemize}
The parameters are $H_0$, $\Omega_{m0}$, $H_0r_d$ and $n$, with $r_d$ left free. We use flat priors $H_0\in(50,90)$ km s$^{-1}$ Mpc$^{-1}$, $\Omega_{m0}\in(0.05,0.6)$, $H_0r_d/100\in(80,120)$ km s$^{-1}$ and, as the reference choice, $n\in(0.005,0.5)$. The dependence of the results on the prior on $n$ is studied in Sec.\ \ref{sec:prior}.

\textit{Posterior sampling.} We sample the posterior with the affine-invariant ensemble sampler \texttt{emcee} \cite{emcee,gw}, which copes well with the strong correlation between $\Omega_{m0}$, $H_0r_d$ and $n$. We run three independent ensembles of 16 walkers, each started from over-dispersed positions (with $n$ drawn uniformly over its prior range), for 10\,000 steps, and discard the first 1\,500 steps of each; the walkers lose memory of their starting points after a few hundred steps (Fig.\ \ref{fig:conv}). The integrated autocorrelation time is between 46 and 57 steps for all parameters, so each ensemble contains more than 150 autocorrelation times and the three ensembles together provide $N_{\rm eff}\simeq7\times10^3$ effective samples. The split Gelman--Rubin statistic \cite{gr,vehtari} is below 1.006 for the walker-averaged chains of the three ensembles and below 1.009 when all 48 walkers are treated as separate chains. The acceptance fraction is 0.59 and the Monte-Carlo uncertainty on the 95\% upper limit of $n$ is $0.0007$ (bootstrap over walkers). The diagnostics are given in Appendix \ref{app:conv}.

\textit{Nested sampling.} As an independent check of the sampler and to compute Bayesian evidences, we also run nested sampling \cite{skilling} with \texttt{dynesty} \cite{dynesty} (500 live points, random-walk sampling, stopping at $\Delta\ln\mathcal Z<0.05$, about $1.3\times10^5$ likelihood evaluations per run). For $\Lambda$CDM we use $H(z)=H_0\sqrt{\Omega_{m0}(1+z)^3+1-\Omega_{m0}}$ with the same data and the same priors on $H_0$, $\Omega_{m0}$ and $H_0r_d$. The evidence of the $f(R)$ model is computed with a flat prior $0.001<n<0.7$. Evidences for other priors on $n$ are obtained from the same run, as $\mathcal Z_{\rm new}=\mathcal Z_{\rm wide}\,\langle\pi_{\rm new}(n)/\pi_{\rm wide}(n)\rangle$, where the average is over the posterior sampled with the wide prior and $\pi_{\rm new}$ is supported inside the wide prior.

\subsection{Results}
\begin{figure*}
\centering
\figfile{\textwidth}{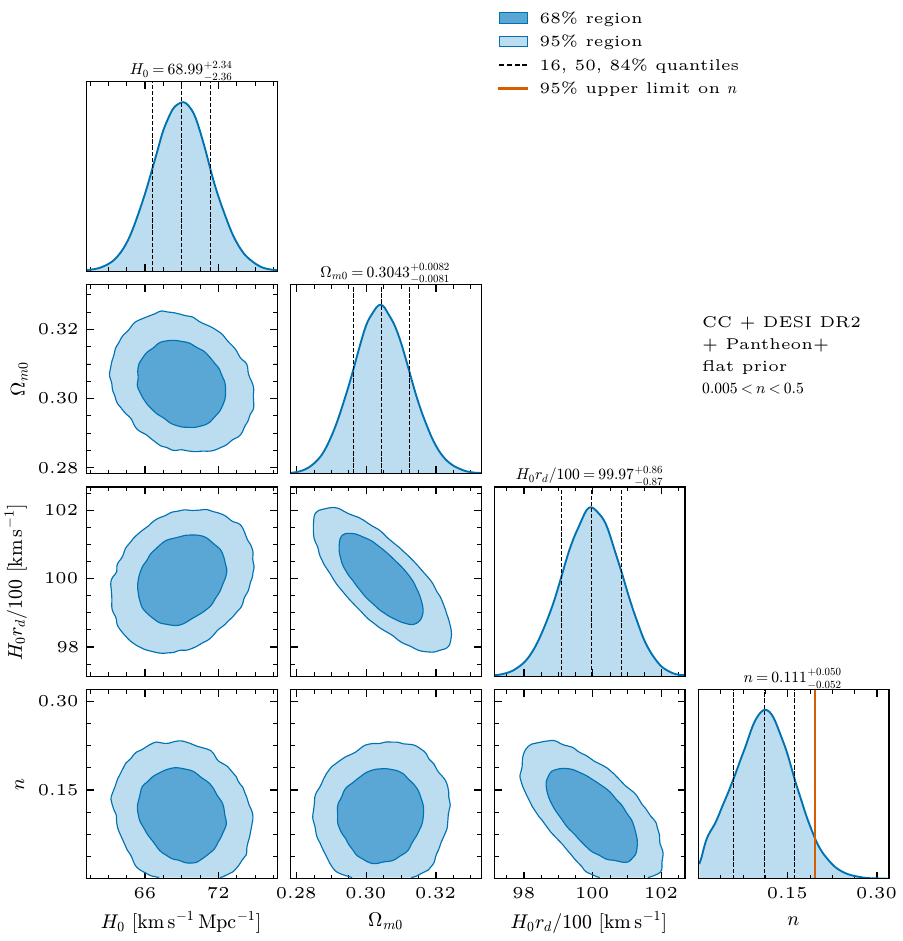}
\caption{Marginalised posterior distributions and 68\% and 95\% credible regions for $(H_0,\Omega_{m0},H_0r_d/100,n)$ from CC+BAO+SNe with the flat prior $0.005<n<0.5$. Dashed lines on the diagonal show the 16, 50 and 84\% quantiles; the solid vertical line marks the 95\% upper limit $n<0.195$. Three independent ensembles of 16 walkers $\times$ 10\,000 steps (1\,500 discarded).}
\label{fig:corner}
\end{figure*}

\begin{figure}
\centering
\figfile{\columnwidth}{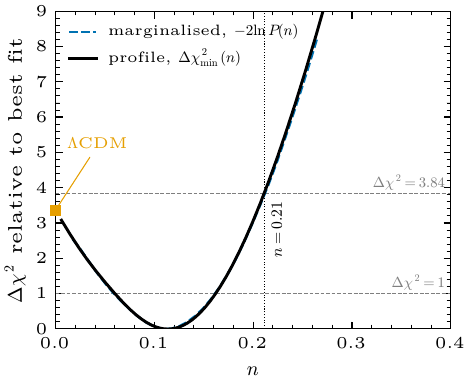}
\caption{Profile $\Delta\chi^2$ (solid) and marginalised $-2\ln P(n)$ (dashed) as a function of $n$, relative to the best fit ($\chi^2_{\rm min}=1427.13$ at $n\simeq0.11$); the two curves nearly coincide. Horizontal dashed lines mark $\Delta\chi^2=1$ and $3.84$, and the profile reaches $3.84$ at $n=0.211$. The square marks $\Lambda$CDM ($n\to0$, $\Delta\chi^2=3.37$).}
\label{fig:prof}
\end{figure}

The constraints are given in Table \ref{tab:2} and Fig.\ \ref{fig:corner}. For the reference prior we find $n<0.195$ at 95\% confidence, that is $n<0.20$ to the precision quoted in the abstract. The profile likelihood (Fig.\ \ref{fig:prof}) gives a limit of about $0.21$ (where $\Delta\chi^2=3.84$); it differs from the marginalised limit only through the threshold used, since the marginalised $-2\ln P(n)$ and the profile $\Delta\chi^2$ nearly coincide, which shows that the posterior of $n$ is close to Gaussian. The value of $H_0$ is set essentially by the CC data. Without an external calibration of the supernovae or of $r_d$, the supernovae and BAO cannot fix $H_0$ themselves, which explains its large uncertainty. The result should therefore not be read as bearing on the Hubble tension. Note also that $\Omega_{m0}$ is defined with the factor $F$, as in Eq.\ (\ref{eq:13b}).

The strongest correlations are between $\Omega_{m0}$ and $H_0r_d$ (correlation coefficient $-0.75$) and between $H_0r_d$ and $n$ ($-0.62$). The second means that a larger $n$ can be partly compensated by a smaller $H_0r_d$. The correlation of $n$ with $H_0$ ($-0.14$) and with $\Omega_{m0}$ ($+0.05$) is weak. The posterior of $n$ peaks near $0.11$ (median $0.111$, 68\% interval $0.059$--$0.161$). With the flat prior its central 95\% interval is $0.018$--$0.213$, so $n=0$ lies only just outside it; this is a feature of the prior, as shown in Sec.\ \ref{sec:prior}, and the evidence ratio of Sec.\ \ref{sec:bayes} is inconclusive. We therefore quote an upper limit and do not claim a detection of $n\neq0$.

\begin{table}
\centering
\begin{tabular}{lc}
\hline
Parameter & Constraint\\
\hline
$H_0$ [km s$^{-1}$ Mpc$^{-1}$] & $69.0^{+2.3}_{-2.4}$\\
$\Omega_{m0}$ & $0.304\pm0.008$\\
$H_0r_d$ [km s$^{-1}$] & $9997^{+86}_{-87}$\\
$n$ & $0.111^{+0.050}_{-0.052}$; $\;n<0.195$ (95\%)\\
\hline
\end{tabular}
\caption{Medians with 68\% intervals, and the 95\% upper limit on $n$, from CC+BAO+SNe, for the flat prior $0.005<n<0.5$ (three ensembles of 16 walkers, pooled).}
\label{tab:2}
\end{table}

The minimum $\chi^2$ is $1427.13$ for the model, near $n=0.11$, and $1430.50$ for $\Lambda$CDM, which has one parameter fewer. For $1635$ data points this gives $\Delta\chi^2=-3.37$, $\Delta{\rm AIC}=-1.37$ and $\Delta{\rm BIC}=+4.03$ (model minus $\Lambda$CDM) \cite{aic,bic}. The improvement in $\chi^2$ corresponds to about $1.8\sigma$ for one additional parameter. It is not significant: AIC shows only a weak preference for the model, while BIC favours $\Lambda$CDM.

Table \ref{tab:chi} shows where the difference in $\chi^2$ arises, comparing the best fit of each model. Most of it comes from the supernovae, with a smaller part from BAO, while the CC data do not distinguish between the two.

\begin{table}
\centering
\begin{tabular}{lcccc}
\hline
 & CC & BAO & SNe & Total\\
\hline
$\Lambda$CDM & 14.36 & 10.88 & 1405.26 & 1430.50\\
This model & 14.38 & 10.05 & 1402.70 & 1427.13\\
\hline
\end{tabular}
\caption{Contributions to the minimum $\chi^2$. The $\Lambda$CDM best fit has $H_0=69.7$ km s$^{-1}$ Mpc$^{-1}$, $\Omega_{m0}=0.304$ and $H_0r_d=10101$ km s$^{-1}$; the best fit of this model has $H_0=69.0$ km s$^{-1}$ Mpc$^{-1}$, $\Omega_{m0}=0.304$, $H_0r_d=9996$ km s$^{-1}$ and $n=0.113$.}
\label{tab:chi}
\end{table}

\subsection{Dependence on the prior on $n$}
\label{sec:prior}
The data say little about $n$ close to zero, where the model approaches $\Lambda$CDM, so the upper limit could in principle depend on the prior. We therefore repeat the analysis for several priors (Table \ref{tab:prior}; Fig.\ \ref{fig:prior}). For flat priors the limit is stable at $n<0.195$--$0.197$, whatever the lower bound (0.001 to 0.02) and the upper bound (0.3 to 0.7). A prior that is uniform in $\ln n$, which gives equal weight to each decade of $n$, places about 24\% of the posterior at $n<0.01$ (0.8\% for the flat prior) and gives a tighter limit, $n<0.165$ to $0.169$. The central 95\% interval of this posterior extends down to the lower edge of the prior ($n\simeq0.001$), so with it the apparent offset from $n=0$ seen for the flat prior disappears. We quote the flat prior as the reference result, for comparison with earlier work, together with the logarithmic-prior value.

\begin{table}
\centering
\begin{tabular}{lcc}
\hline
Prior on $n$ & Median & 95\% limit\\
\hline
flat $(0.005,\,0.5)$ [reference] & 0.111 & 0.195\\
flat $(0.001,\,0.5)$ & 0.111 & 0.196\\
flat $(0.02,\,0.5)$ & 0.114 & 0.197\\
flat $(0.005,\,0.3)$ & 0.112 & 0.196\\
flat $(0.005,\,0.7)$ & 0.112 & 0.196\\
flat $(0.001,\,0.7)$ & 0.111 & 0.196\\
log-uniform $(0.005,\,0.5)$ & 0.070 & 0.169\\
log-uniform $(0.001,\,0.5)$ & 0.051 & 0.165\\
\hline
\end{tabular}
\caption{Median and 95\% upper limit on $n$ for different priors. The reference row and the last row are direct runs; the other rows are obtained from a run with the wide prior $0.001<n<0.7$ by truncation (flat priors) or reweighting (log-uniform $(0.005,0.5)$). Reweighting the wide run to the log-uniform $(0.001,0.5)$ prior gives a limit $0.165$, in agreement with the direct run.}
\label{tab:prior}
\end{table}

\subsection{Bayesian model comparison}
\label{sec:bayes}
Nested sampling gives $\ln\mathcal Z=-724.42\pm0.13$ for $\Lambda$CDM and $\ln\mathcal Z=-724.32\pm0.13$ for the $f(R)$ model with a flat prior $0.001<n<0.7$. The nested-sampling posterior of $n$ agrees with the ensemble sampler (median $0.109$, 95\% limit $0.196$). Because $n$ is the only additional parameter, the Bayes factor depends on its prior through the Occam factor, and we list it for several priors in Table \ref{tab:bayes}. All values satisfy $|\ln B|<1$, which is conventionally regarded as inconclusive \cite{kr}, and the sign changes between narrow and wide priors. The data therefore do not provide a preference for either model, in line with the information criteria above.

\begin{table}
\centering
\begin{tabular}{lc}
\hline
Prior on $n$ & $\ln B_{f(R),\Lambda{\rm CDM}}$\\
\hline
flat $(0.005,\,0.3)$ & $+0.96\pm0.18$\\
flat $(0.005,\,0.5)$ [reference] & $+0.44\pm0.18$\\
flat $(0.001,\,0.5)$ & $+0.44\pm0.18$\\
flat $(0.001,\,0.7)$ & $+0.10\pm0.18$\\
flat $(0.005,\,1.0)$ & $-0.26\pm0.18$\\
log-uniform $(0.005,\,0.5)$ & $+0.79\pm0.18$\\
log-uniform $(0.001,\,0.5)$ & $+0.65\pm0.18$\\
\hline
\end{tabular}
\caption{Logarithm of the Bayes factor of the $f(R)$ model against $\Lambda$CDM (positive favours $f(R)$) for different priors on $n$. The error is the nested-sampling uncertainty on the two evidences. The case $(0.005,1.0)$ assumes negligible posterior probability at $n>0.7$.}
\label{tab:bayes}
\end{table}

\subsection{Effect on the expansion history}
To isolate the effect of $n$, we compare the model with $\Lambda$CDM at the same $H_0$ and $\Omega_{m0}=0.304$. For $n=0.11$, $H(z)$ is higher by about $1.1\%$ at $z=0.3$ and $1.6\%$ at $z=1$, and the difference falls to about $0.2\%$ at $z=2$. For $n=0.2$ the difference reaches about $3\%$. The present value of $\omega_{\rm eff}$ changes from $-0.70$ in $\Lambda$CDM to $-0.67$ for $n=0.11$, and the onset of acceleration moves only from $z\simeq0.66$ to $z\simeq0.64$. These small differences explain why the current background data cannot clearly separate the two models. Note that $\Omega_{m0}$ here is defined with the factor $F$, as in Eq.\ (\ref{eq:13b}).

\section{Conclusion}
\label{sec:4}
We have revisited the $f(R)$ model $f(R) = R - \alpha R_C (R/R_C)^n$ with $0<n<1$ and $\alpha,R_C>0$, using dynamical system analysis and recent background data.

The de Sitter point $P_2$, with $\omega_{\rm eff}=-1$, is a stable spiral for all $0<n<1$. The points $P_3$ and $P_4$ are also linearly stable in parts of this range, but there $R<0$ and the model is not defined. $P_2$ is therefore the only physical attractor among the isolated fixed points. The matter point, obtained as the limit $m\to+0$, is a saddle, and our numerical solution passes from matter domination to the de Sitter state.

From cosmic chronometers, DESI DR2 BAO and Pantheon+ supernovae we obtain $n<0.20$ at 95\% confidence for a flat prior ($n<0.195$ to three digits), with a posterior that peaks at $n\simeq0.11$. The limit is stable under changes of the bounds of a flat prior and under a change of sampler, but it tightens to $n<0.17$ for a logarithmic prior, and the Bayes factor with respect to $\Lambda$CDM is inconclusive ($|\ln B|<1$) for all priors we tried. The data remain compatible with $\Lambda$CDM.

This constraint concerns the background expansion only. It is much weaker
than the local gravity bound $n\lesssim10^{-10}$
\cite{ct08,r16} and should not be
read as evidence that larger values of $n$ are physically viable. The analysis also neglects cosmological perturbations. Including growth of structure and cosmic microwave background data is a natural extension.
\section*{Declaration of competing interest}
The author declares no known competing financial interests or personal
relationships that could have appeared to influence this work.

\section*{Declaration of generative AI and AI-assisted technologies
in the manuscript preparation process}
During the preparation of this work the author used Claude (Anthropic)to revise wording and check selected calculations.

\begin{acknowledgments}
I thank Rahul Roy and Abhijit Bandyopadhyay for useful discussions.
I extend my appreciation to the Department of Physics at RKMVERI  and Center for Quantum Engineering, Research and Education, TCG CREST for generously providing the essential departmental resources necessary for my work.
\end{acknowledgments}

\section*{Data availability}
All observational data used in this work are publicly available from the cited sources. The analysis code and the posterior samples are available from the author on request.

\begin{figure*}
\centering
\figfile{0.78\textwidth}{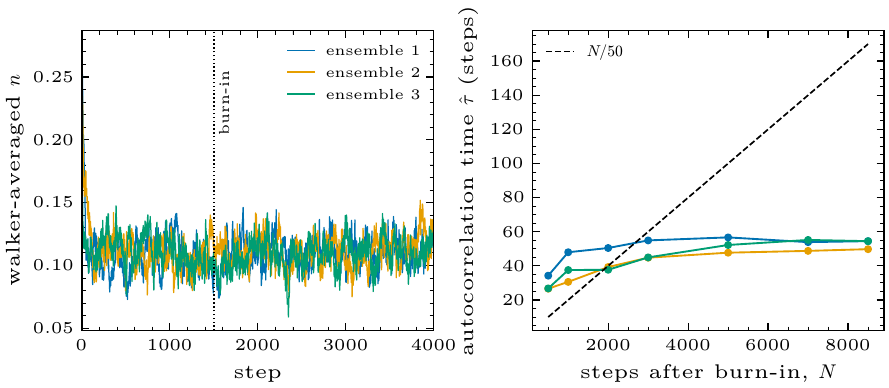}
\caption{MCMC convergence. Left: walker-averaged $n$ for the three independent ensembles, started from over-dispersed positions. The dotted line marks the 1\,500-step burn-in. Right: integrated autocorrelation time of $n$ as a function of the chain length. It stabilises at about 50 steps, well below the $N/50$ rule of thumb (dashed).}
\label{fig:conv}
\end{figure*}

\begin{figure*}
\centering
\figfile{0.78\textwidth}{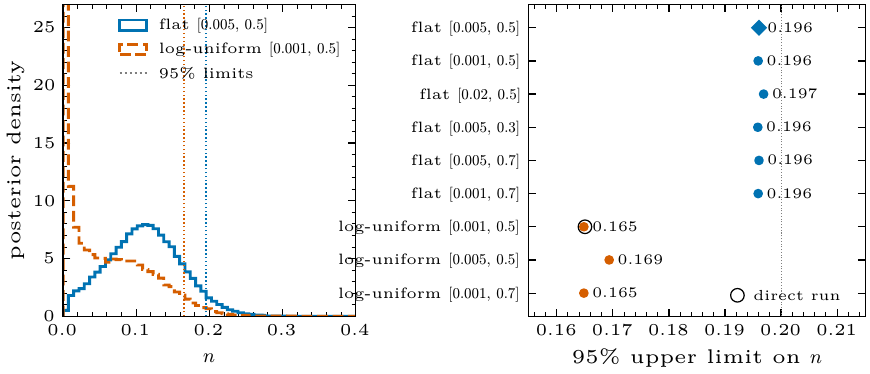}
\caption{Prior sensitivity of the constraint on $n$. Left: posterior of $n$ for the reference flat prior and for a log-uniform prior; dotted lines are the 95\% limits. Right: 95\% upper limit for different priors on $n$. Flat priors give $0.195$--$0.197$ whatever the bounds, and log-uniform priors give $0.165$--$0.169$. The open circle is the direct run with the log-uniform prior; the other points are obtained from the run with the wide prior $0.001<n<0.7$, except for the diamond (the reference direct run).}
\label{fig:prior}
\end{figure*}

\makeatletter
\renewcommand{\p@subsection}{}
\makeatother
\setcounter{subsection}{0}
\renewcommand{\thesubsection}{\Alph{subsection}}
\section*{Appendix}
\subsection{Numerical implementation}
\label{app:num}
The background equations (\ref{eq:a22})--(\ref{eq:a24}) are integrated with the LSODA solver \cite{hin83,pet83} (relative tolerance $10^{-10}$), with the initial conditions of Sec.\ \ref{sec:obs}. To make long chains affordable, $\Omega_m(N)$ and $\int(x_3-2)\,dN$ are tabulated on a grid of 599 values of $n$ between $0.0005$ and $0.75$ (spacing $2.4\times10^{-4}$ below $n=0.01$ and $1.3\times10^{-3}$ above) and a grid in $N$ of step $0.002$, and interpolated in $n$ with a four-point Lagrange formula. Compared with direct integration at 60 random points of the posterior region, the $\chi^2$ obtained from the tabulated background differs by at most $2.5\times10^{-3}$ (mean $-5\times10^{-4}$), and at 30 points drawn over the whole prior range by at most $9\times10^{-3}$, which is negligible compared with $\Delta\chi^2\sim1$. The $\chi^2$ at the reference point $(H_0,\Omega_{m0},H_0r_d/100,n)=(69.1,0.304,100.1,0.11)$ is $1427.29$.

The present epoch is the solution of $\Omega_m(N_0)=\Omega_{m0}$. We checked, for values of $n$ spread over $(0.005,0.5)$, that this equation has a single root for $\Omega_{m0}>0.05$, so the choice of $N_0$ is unambiguous.

The dependence on the initial condition $y_i^{\rm in}$ was tested by minimising $\chi^2$ over $(H_0,\Omega_{m0},H_0r_d)$ at $n=0.05$, $0.11$ and $0.19$ for $y_i^{\rm in}=10^{-4}$, $10^{-3}$ and $10^{-2}$. The minimum $\chi^2$ changes by at most $0.06$ and the best-fit parameters do not change at the quoted precision.

\subsection{Convergence diagnostics}
\label{app:conv}
Table \ref{tab:conv} gives the diagnostics of the three ensembles used for the reference prior. $N_{\rm eff}=N_{\rm steps}N_{\rm walkers}/\tau$, with $\tau$ the largest integrated autocorrelation time of the four parameters. The autocorrelation estimate is stable once the chains are longer than about $2000$ steps (Fig.\ \ref{fig:conv}, right panel), and $N/\tau>50$ is satisfied by a wide margin for each ensemble.

\begin{table}[H]
\centering
\begin{tabular}{lccccc}
\hline
 & $\tau$ range (steps) & $N/\tau$ & $N_{\rm eff}$ & median $n$ & $n_{95}$\\
\hline
ensemble 1 & 50.8--54.5 & 156 & 2\,500 & 0.1103 & 0.1959\\
ensemble 2 & 45.7--54.4 & 156 & 2\,500 & 0.1112 & 0.1955\\
ensemble 3 & 50.3--57.2 & 149 & 2\,400 & 0.1111 & 0.1941\\
pooled & 45.7--57.2 & -- & 7\,400 & 0.1109 & 0.1952\\
\hline
\end{tabular}
\caption{Convergence diagnostics after discarding 1\,500 steps; $N=8\,500$ steps per walker for each ensemble of 16 walkers.}
\label{tab:conv}
\end{table}

The split Gelman--Rubin statistics for $(H_0,\Omega_{m0},H_0r_d,n)$ are $(1.0045,1.0053,1.0046,1.0039)$ for the walker-averaged chains of the three ensembles, and $(1.0046,1.0088,1.0089,1.0059)$ when each of the 48 walkers is treated as a chain. The acceptance fraction is $0.59$ for each ensemble. The three independent 95\% limits on $n$, $0.1959$, $0.1955$ and $0.1941$, agree within the bootstrap uncertainty of the pooled value ($0.1952\pm0.0007$).

\subsection{Prior dependence}
\label{app:prior}
Figure \ref{fig:prior} shows the posteriors of $n$ for the reference flat prior and for a prior that is uniform in $\ln n$, and the 95\% limits for all priors in Table \ref{tab:prior}.

\subsection{Eigenvalues at the de Sitter point}
\label{app:p2}
At $P_2=(0,-1,2)$ the Jacobian of the system (\ref{eq:a22})--(\ref{eq:a24}), with $m=n(x_2+x_3)/x_3$, is
\begin{equation*}
J(P_2)=\begin{pmatrix}-2&-3&-1\\ -1+4/n&0&2\\ -4/n&0&-4\end{pmatrix},
\end{equation*}
whose characteristic polynomial is
\begin{equation*}
\det\left(J-\lambda\mathbb 1\right)=-(\lambda+3)\left[\lambda^2+3\lambda+\frac{8-4n}{n}\right].
\end{equation*}
The roots are $\lambda_1=-3$ and $\lambda_{2,3}=-\tfrac32\pm\tfrac{i}{2}\sqrt{(32-25n)/n}$ (Sec.\ \ref{sec:3}); for $0<n<1$ the discriminant is negative, so the pair is complex with real part $-3/2$.

\end{document}